\documentclass[aps,pre,amssymb, amsmath, reprint,longbibliography, twocolumn,final]{revtex4-2}
\usepackage{graphicx}
\usepackage{amsmath}
\usepackage{enumerate}
\usepackage{float}
\usepackage{xcolor}
\usepackage{soul}
\usepackage{hyperref}
\usepackage[a-1b]{pdfx}
\usepackage[caption=false]{subfig}

\begin{document}

\title{Role of dilution in disordered ferromagnets at finite temperature}
\author{Niharika Bhuyan} 
\author{Diana Thongjaomayum}
\affiliation{Department of Physics, Tezpur University, Assam 784028, India}
\email{dianat@tezu.ernet.in}

\date{\today}

\begin{abstract}
We study the influence of spatial arrangement of magnetic sites on avalanche dynamics in the presence of on-site disorder and dilution at finite temperature. 
Starting with a triangular lattice, we systematically remove one of its three constituent sublattices and investigate how magnetic behaviour changes between different concentration $c_s=1$ to $c_s=0$ (honeycomb lattice). 
On dilution the range of disorder and temperature with power-law avalanche distribution, becomes limited.
The method of dilution also affects the magnetic properties. We find systematic and random dilution produce different hysteresis and avalanche behaviour at the same concentration. Power-law scaling breaks down earlier in randomly diluted systems compared to systematically diluted ones. Interestingly,  at low temperature and disorder, when the system is randomly diluted to retain only $10\%$ of its sites, it shows the familiar wasp waisted hysteresis loop observed in magnetic rocks.

\end{abstract}
\maketitle
\section{Introduction}

The random field Ising model (RFIM) was employed to study Barkhausen noise in ferromagnetic materials \cite{belanger1991random}. Random field incorporates a quenched disorder in the system that captures the free energy landscape and could explain the abrupt responses when the system is driven by an external field. Extensive studies have been carried out on different lattices viz. square \cite{ztrfimcriticality}, triangular \cite{zttriangular} and $3D$ lattices \cite{3dztrfim} mainly to look for the presence of criticality in these systems. Exact analytical results of zero temperature RFIM on a Bethe lattice have also established the existence of critical hysteresis for lattices with coordination number $z\ge4$ \cite{ztbethe,sabhapandit2000distribution}. The criticality is absent for all $z=3$ systems such as honeycomb lattice \cite{mijatovic2021nonequilibrium}, Generalised Petersen Graph (GP)\cite{6w6f-y2d9} and two-leg ladder \cite{sabhapandit2004absence}. 

Real magnetic systems including magnetic rocks, alloys and soft magnetic composites, often contain non-magnetic components and defects that modify their physical and magnetic properties. Such defects has been studied by introducing site dilution in the zero-temperature RFIM. 
Kharwanlang et. al. studied zt-RFIM on dilute Bethe lattice to replicate magnetic rocks and obtain exact solutions governing the hysteretic behaviour. At low disorder ($\sigma<0.5$) and low concentration of magnetic sites ($c=0.1$), a wasp waisted hysteresis was observed \cite{PhysRevE.85.011124}. These kind of loops are formed due to components with different coercivity and remenance. Such loops have been reported in magnetic minerals like magnetite ($Fe_3O_4$), maghemite ($\gamma Fe_2O_3$), titanomagnetite
($Fe_{2-y}Ti_yO-3$) etc \cite{PhysRevE.85.011124,potbelly,minerals}.  Hysteresis, thus provides a non evasive tool for determination of magnetic components in sample rocks. In recent experiments the wasp-waisted behaviour was observed in a range of materials including high $Ni-$doped lanthanum orthoferrite \cite{maity2026investigation}, rare-earth orthoferrite single crystal $Sm_{0.15}Dy_{0.85}FeO_3$ at $1.8 K$ \cite{zhang2019spin}, the frustrated pyrochlore $Dy_{2-x}Eu_xTi_2O_7$ at high $Eu$ content and $CoFe_2O_4$ nanopowder at low temperature \cite{singh2021wasp, magno2017wasp}. Studies on Blume-Emery-Griffth model have reported similar hysteresis behaviour as in the dilute RFIM \cite{goicoechea1995random, sumedha2026glauber}.

In magnetic systems, the interaction between spins can lead to sudden collective spin flips known as avalanches. The distribution of avalanche sizes often follows a power law, indicating the occurrence of events over a wide range of sizes and the scale invariance feature \cite{sethna1993hysteresis,xu2015barkhausen,Bohn2018, powerlaw}.
Such avalanche behaviour  has been observed in the lattices mentioned earlier and also on dilute triangular lattice studied in zero temperature RFIM. The robustness of the power-law is reflected from its prevalence even at finite temperature whereby critical hysteresis earlier observed in the zero temperature disappears. Studies on square \cite{finitetemp2d}, triangular \cite{bhuyan2026analysis} and $3D$ lattices \cite{3drfim,miga2009three} have shown that the power law prevails only at low temperature $T$ and intermediate disorder $\sigma$. On a triangular lattice, power-law fails when $K=1/T<0.2$ and $\sigma>6$ \cite{bhuyan2026analysis}. 

This work addresses the effects of dilution on hysteresis and avalanche dynamics in the finite-temperature RFIM on a triangular lattice. Dilution is added using two methods: a) Systematic dilution and b) Random dilution, discussed later in section~\ref{sec:model}.

\section{The Model}
\label{sec:model}
We consider the random-field Ising model (RFIM) on a two-dimensional triangular lattice with periodic boundary conditions. The Hamiltonian is given by \cite{PhysRevE.85.011124}

\begin{equation}
H = -J \sum_{\langle i, j \rangle}c_i c_j s_i s_j \;-\; \sum_i h_i c_i s_i \;-\; H_{ext} \sum_i c_i s_i
\end{equation}

Here the Ising spins  $s_i=\pm1$ interact through a ferromagnetic nearest-neighbour exchange interaction $J>0$, which is set to unity $(J=1)$ throughout this study.
The variable $c_i\in{0,1}$ specifies whether a lattice site contains a magnetic spin or not. The random fields $h_i$ at each site is independently sampled from a Gaussian distribution with mean zero. The disorder strength is charactertised by the standard deviation $\sigma$, of the distribution. Both the random fields and the site occupations are quenched over time. The spins flip under the applied external magnetic field $H_{ext}$ according to finite-temperature Glauber dynamics. 
The probability of flipping an occupied spin $s_i$ is given by \cite{glauber, sethna1993hysteresis}.

\begin{equation}
P(s_i) = \frac{1}{1 + e^{2e_i/k_BT}}
\label{eq:probability}
\end{equation}

where $e_i$ is the local field energy at site $i$ and is given by
\begin{equation}
  e_i = s_i\left(J\sum_{j} c_j s_j + h_i + H_{\mathrm{ext}}\right)
\end{equation}
\\ $k_B$ is the Boltzmann constant, and $T$ is the temperature of the heat bath which is coupled to the system.  

Starting with $H_{ext}$ at a negative saturation and all the spins down we increase $H_{ext}$ in small discrete steps until all the spins are up. 
At each field value, all the spins are relaxed with probability $P(s_i)$. This single sweep relaxation of all sites represents one Monte-Carlo cycle. After $t$ Monte-Carlo cycle, the magnetization per occupied magnetic site is calculated as:
\begin{equation}
  m(H_{\mathrm{ext}})=
\frac{1}{N_{\mathrm{mag}}}
\sum_i c_i s_i 
\end{equation}
where  $N_{mag}$ is the number of magnetic sites present. After reaching positive saturation, we reverse the sweep and decrease $H_{ext}$ in discrete steps until all spins are down, thereby tracing a hysteresis loop.
 During field sweep, a collective change in the spin configuration known as spin avalanche occurs. The distribution of these avalanches is obtained by recording avalanche sizes over independent disorder realizations when the $H_{ext}$ is sweep from negative to positive saturation. We analyse these distributions as functions of temperature, disorder strength, and dilution to investigate the relationship between spatial arrangement of lattice points and magnetic behaviour.
\begin{figure}[htb]
    \centering
    \includegraphics[width=\columnwidth]{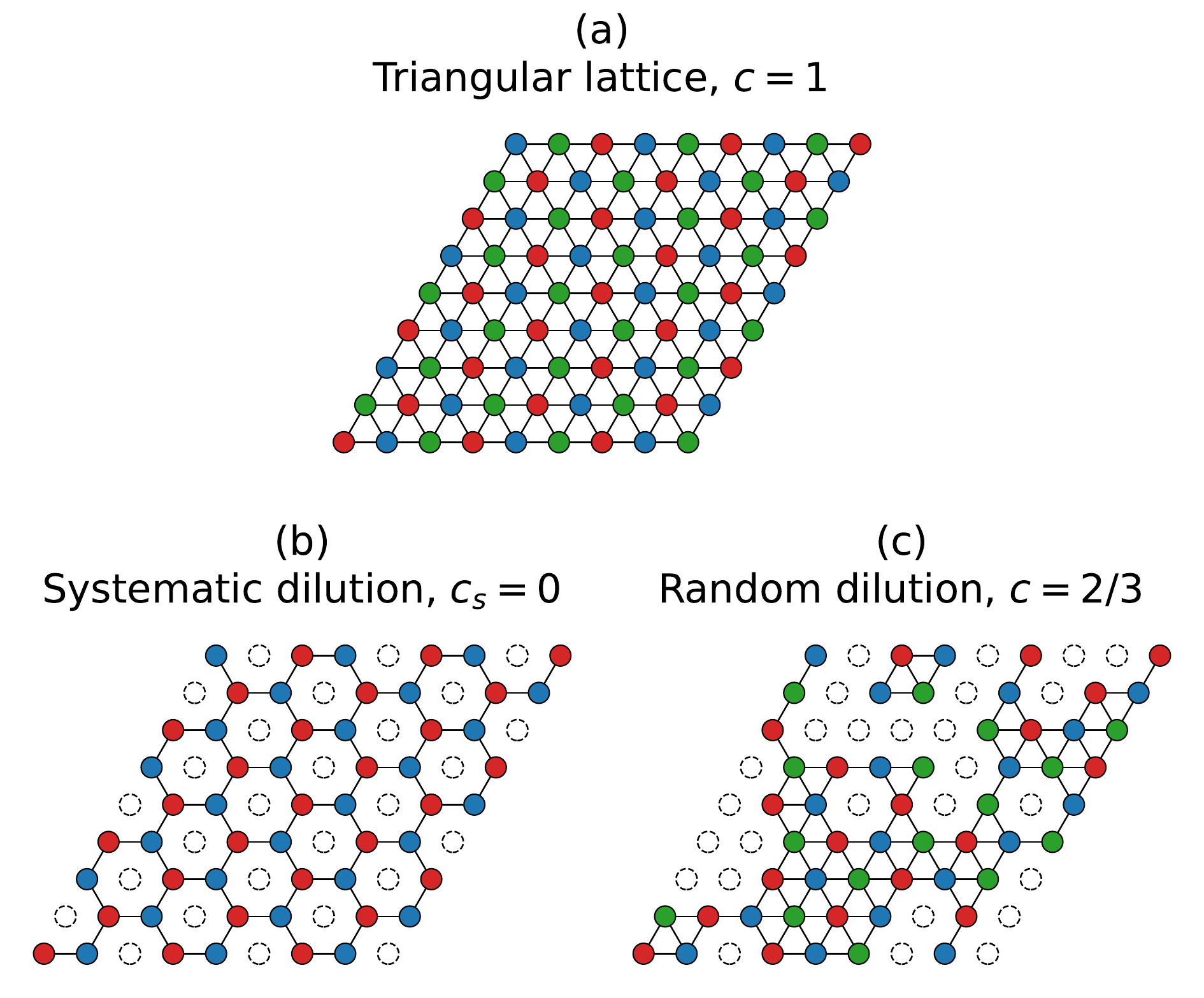}
    \caption{Triangular lattice comprising of three sublattices (red, blue, green). (a)~Systematic dilution: the green sublattice is removed entirely ($c_s=0$), leaving a honeycomb lattice formed by the red and blue sites. (b)~Random dilution: one third of all sites are removed randomly, thereby concentration $c=2/3$. Removed sites are shown as dashed open circles.}
    \label{fig:dilutetriangle}
\end{figure} 
 To investigate the effects of dilution, we consider two different procedures: systematic dilution and random dilution.
A triangular lattices consists of three interpenetrating lattices as shown in Figure~\ref{fig:dilutetriangle}$(a)$. In systematic dilution, one of the sublattices with concentration $c_s$ is gradually diluted starting from $c_s=1$ for a triangular ($z=6$) to $c_s=0$ resulting in a honeycomb structure ($z=3$).
However, in random dilution, concentration $c$ of the magnetic sites are removed randomly due to which different sites have different coordination numbers $z$ ranging from $6$ to $0$ unlike systematic where $z$ ranges from $6$ to $3$. Comparison of systematic and random dilution at same magnetic concentration ($c=0.667$ which corresponds to $c_s=0$ for systematic dilution) shows how the spatial arrangement of magnetic sites affects avalanche behaviour. We also discuss how dilution influences the ranges of temperature and disorder over which power-law behaviour persists.
\section{Results}
All the simulations are performed for a system size of $999\times999$ and averaged over $1000$ different configuration of localized disorder unless mentioned otherwise. We consider $H_{ext}$ in steps of $0.01$ in the range $(-4,4)$. We choose the Monte Carlo step $t = 50$, at which the system stays in a non-equilibrium state for all values of temperature and disorder strength considered here. Although the relaxation time varies with these parameters, this choice does not affect the underlying physics of the non-equilibrium dynamics \cite{bhuyan2026analysis}.
\subsection{Effects Due to Systematic Dilution of Triangular Lattice}
\label{subsec:Vmct}
\begin{figure}[htb]
        \centering
        \includegraphics[width=1\linewidth]
 {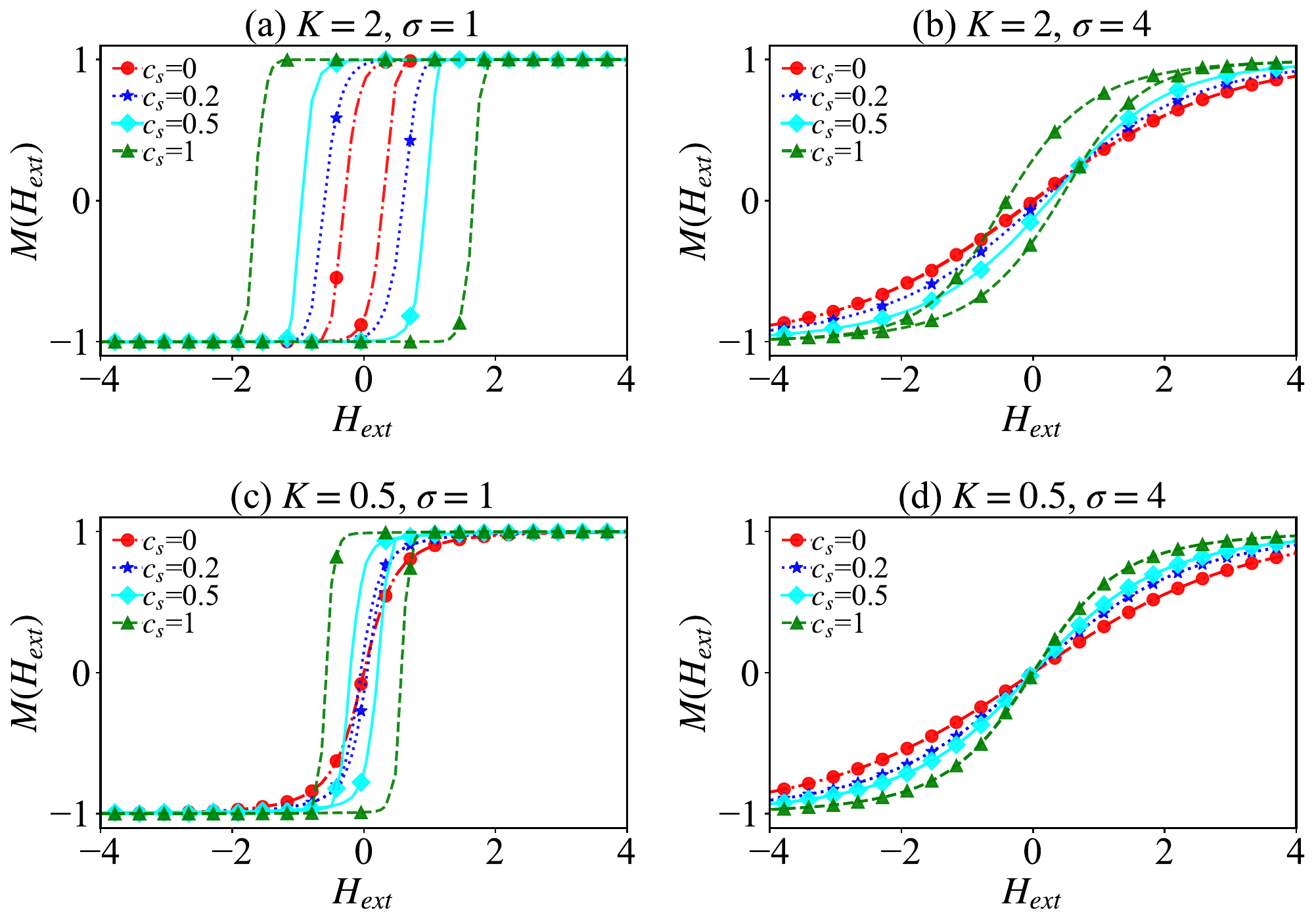}

    \caption{ 
    Hysteresis on a $999\times999$ triangular lattice with sublattice concentration $c_s=1$ which is systematically diluted to $c_s=0$, forming a honeycomb lattice. Data for two other values of $c_s=0.2$ and $0.5$ are also shown. Here two different temperatures $K=2, 0.5$ and disorder $\sigma=1, 4$ are considered.}
    \label{fig:sysconchyst}
    \end{figure}

 Systematic dilution of triangular lattice reduces the coordination number of the system from $z=6$ to $z=3$. Thus, with increased dilution the nearest-neighbour interactions decreases and the spins tend to rise from negative magnetisation at lower values of $H_{ext}$ resulting in reduction of hysteresis loop as evident from Figure~\ref{fig:sysconchyst}. 
 With the increase in temperature or disorder, the correlation between the spins is lowered. The hysteresis loop narrows down and eventually disappears for large temperature and disorder, as shown in figure~\ref{fig:sysconchyst}$(d)$.

\begin{figure}[htb]
        \centering
         \includegraphics[width=1\linewidth]
    {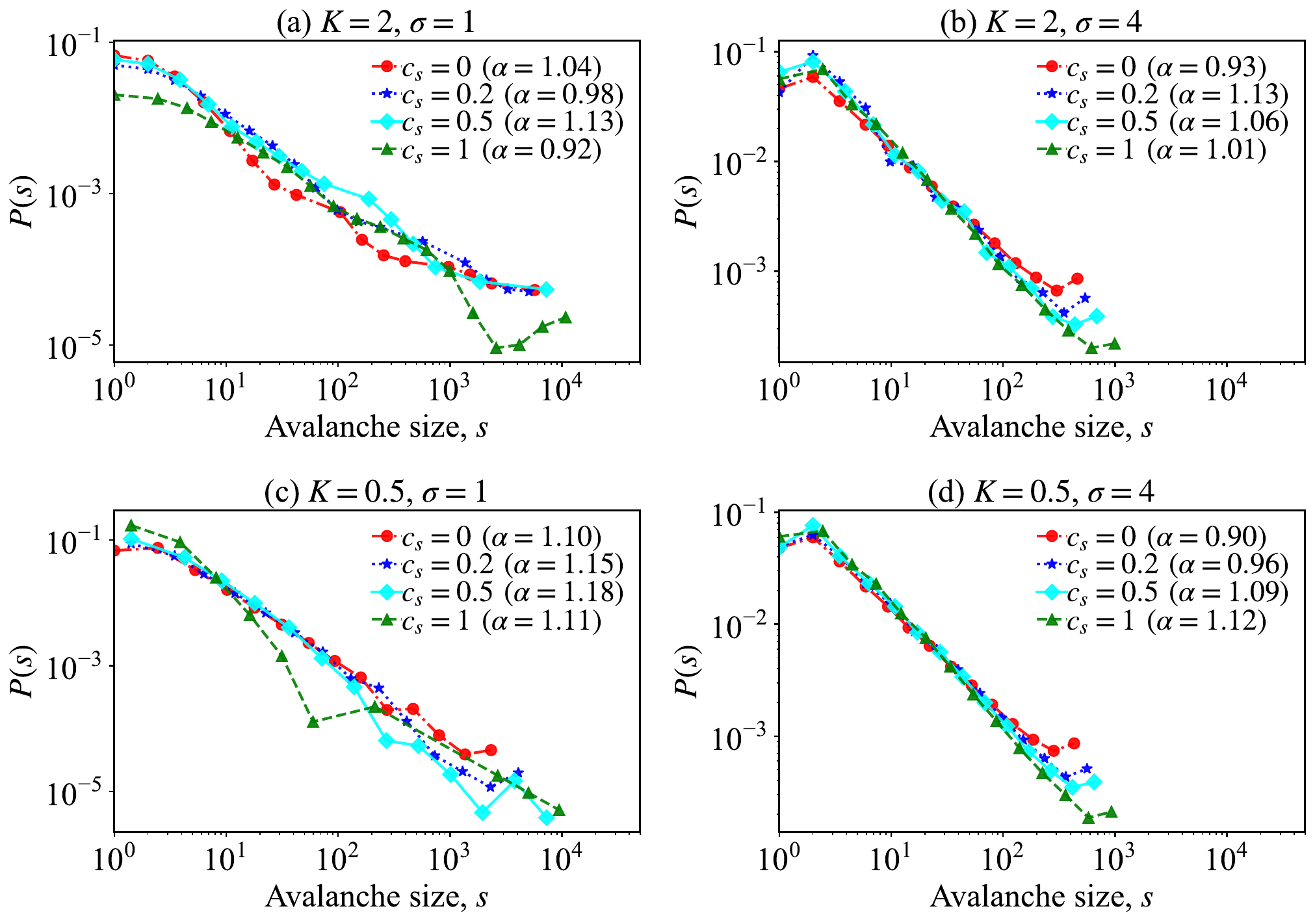}

    \caption{ Avalanche distribution of the systematically diluted triangular lattice for the parameters chosen in Figure~\ref{fig:sysconchyst} (averaged over 1000 realisations of random fields).  }
    \label{fig:sysconcava}
    \end{figure}

The effect of systematic dilution on the avalanche distribution is shown in Figure~\ref{fig:sysconcava}. The figure indicates that the largest avalanche size decreases with decreasing $c_s$. This is because, with increasing dilution, the nearest-neighbour interactions per spin decrease, which limits the propagation of avalanches, thereby reducing the occurrence of large avalanches. 
For fixed $K=2$, increasing disorder from $\sigma=1$ to $4$ at various concentration $c_s$ results in the reduction of the largest avalanche size by over a decade as shown in Figure~\ref{fig:sysconcava}$(a)$ and $(b)$. At higher disorder, the avalanche-size distribution is less sensitive to dilution compared to low disorder as evident from the avalanche distributon curves collapsing into each other for $\sigma=4$. This is due to the dominance of the strong random fields over the coordination number for avalanche propagation. Similar trends are also observed for $K=0.5$ shown in Figure~\ref{fig:sysconcava}$(c)$ and $(d)$.

\begin{figure}[htb]
    \centering
    \includegraphics[width=\columnwidth]{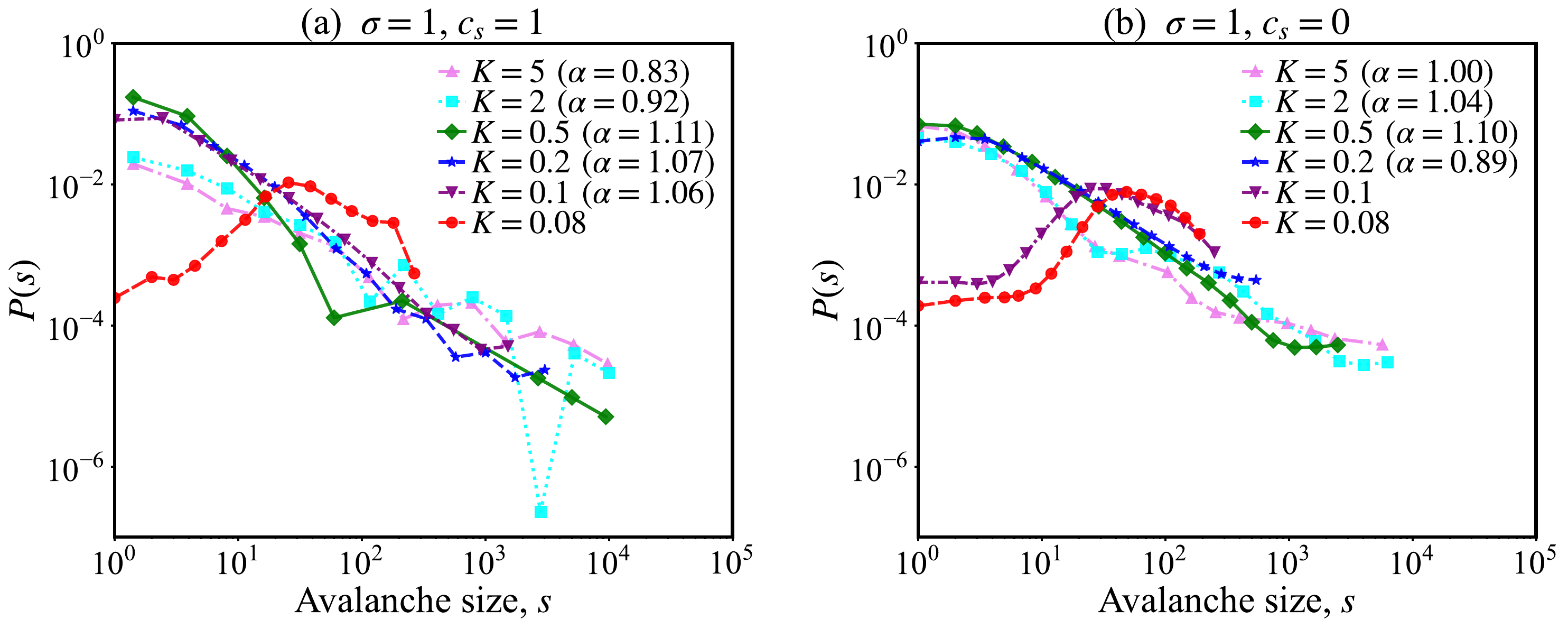}\par\medskip
    \includegraphics[width=\columnwidth]{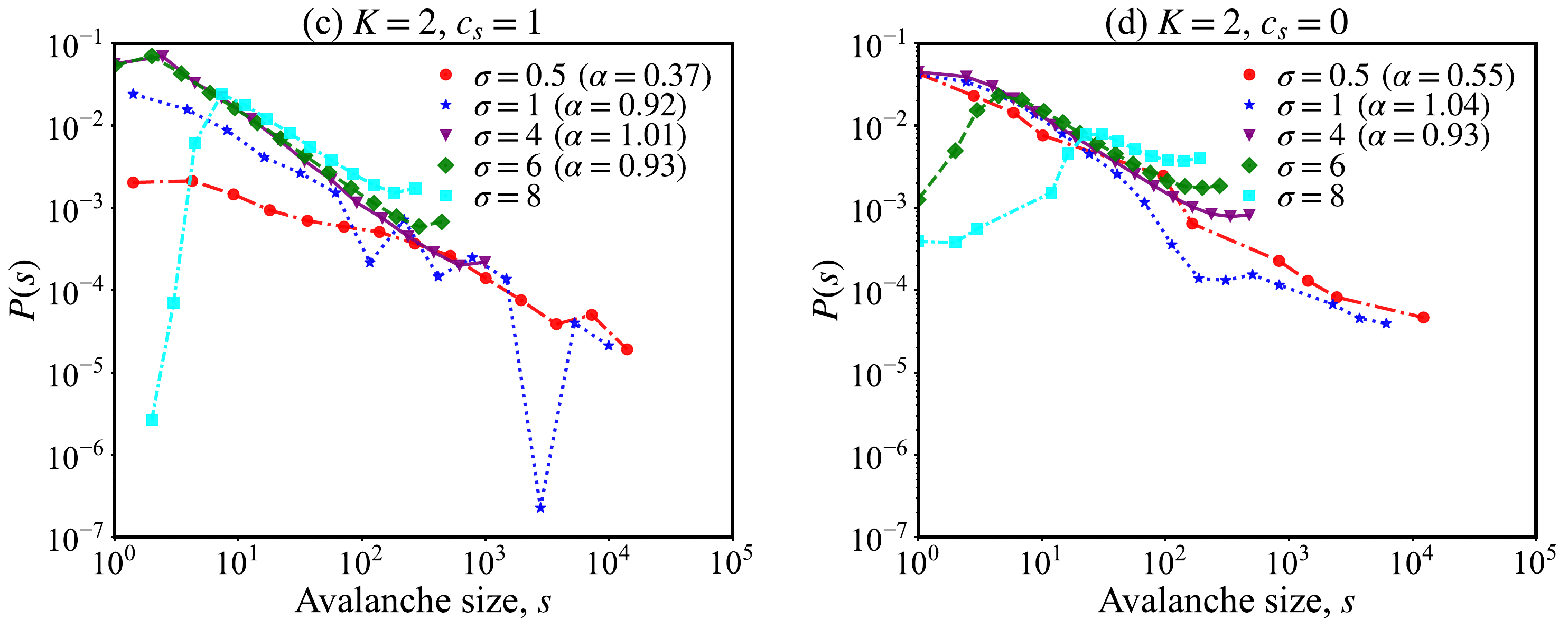}
    \caption{ Avalanche dynamics of a $999\times999$ lattice.
    (a)~Triangular ($c_s=1$), $\sigma=1$, $K=0.08, 0.1, 0.2, 0.5, 2, 5$.
    (b)~Honeycomb ($c_s=0$), $\sigma=1$, same $K$ as in (a).
    (c)~$c_s=0$, $K=2$, $\sigma=0.5, 1, 4, 6, 8$.
    (d)~$c_s=1$, $K=2$, same $\sigma$ as in (c).}
    \label{fig:tempeffectsys}
\end{figure}

For fixed dilution $c_s=1$ and $0$, the temperature dependence of the avalanche-size distributions is analyzed for $\sigma=1$ as shown in Figure~\ref{fig:tempeffectsys} (a) $\&$ (b). For $K=0.1$ the power-law is present at $c_s=1$; however, it fails at $c_s=0$ indicating the range of $K$ following a power law decreases as the concentration of the sublattice is reduced. The same trend holds for $\sigma=4$, which is omitted for brevity.
The effect of disorder for fixed $K=2$ at the same two values of dilution is shown in Figure~\ref{fig:tempeffectsys} (c) $\&$ (d). The maximum avalanche size decreases with increasing disorder due to the reduced correlation among the spins. The critical decay exponent $\alpha$ is higher for $c_s=0$ than at $c_s=1$ for fixed values of $\sigma$ and $K$ in the region where power-law is valid. 
The range of $\sigma$ following power-law decreases as the system gets more diluted. This is obvious from the breakdown of power-law for $\sigma=6$ at $c_s=0$ although it is prevalent for $c_s=1$. Dilution acts as an additional form of disorder, thus shifting the disorder range over which power-law is being followed.

\subsection{Random Dilution}
\begin{figure}[htb]
    \centering
    \includegraphics[width=\columnwidth]{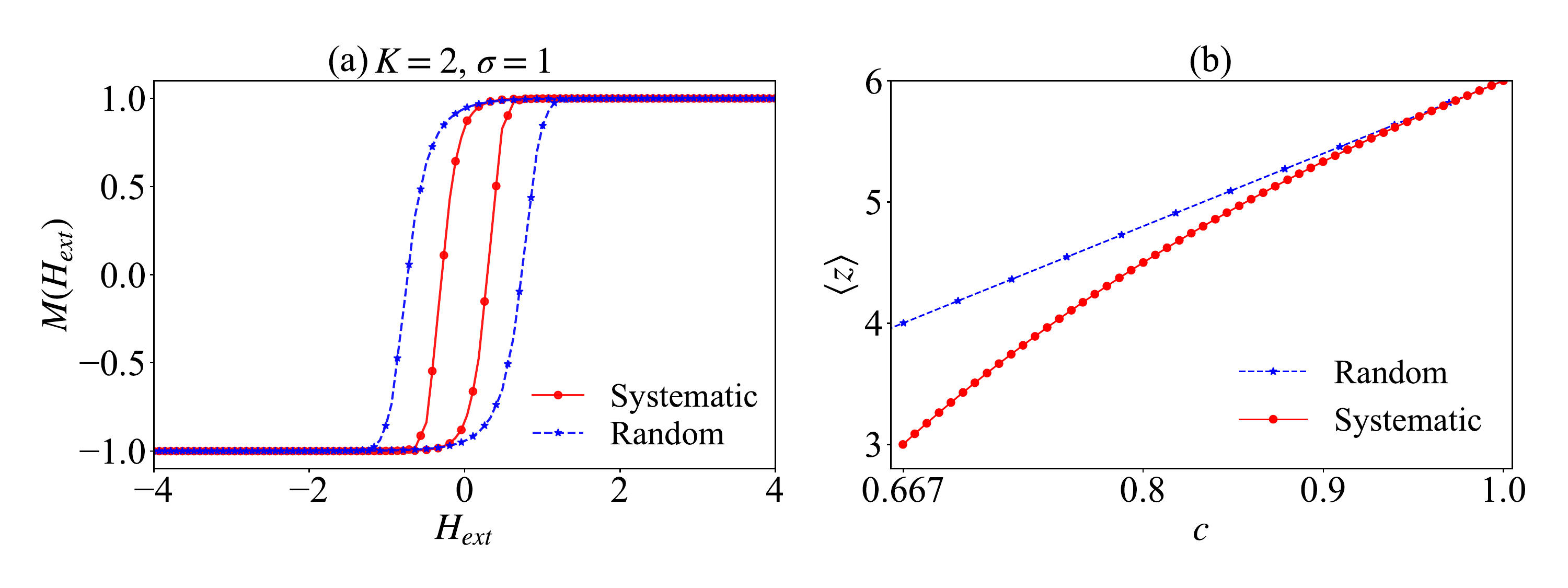}
    \caption{ (a)~Hysteresis of systematically and randomly diluted systems when two-third of the sites are present, for $K=2$ and $\sigma=1$.
    (b)~Mean coordination number as a function of the overall concentration for random and systematic dilution.}
    \label{fig:nnnumber}
\end{figure}

In real systems, vacant sites or non-magnetic components are spread randomly throughout the sample rather than through any systematic removal of a sublattice.
We compare both dilution methods when two-third of the magnetic sites are present, which corresponds to $c_s=0$ and $c=0.667$. The area of the hysteresis loop for the randomly diluted case is larger compared to that of systematic dilution as shown in Figure.~\ref{fig:nnnumber}$(a)$. This is
because even though the same amount of dilution is present, depending upon the arrangement of the occupied sites, the
 average coordination number $<z>$ of the randomly diluted case is larger than that of the systematically diluted systems, as observed in Figure.~\ref{fig:nnnumber}$(b)$.

\begin{figure}[htb]
    \centering
        \includegraphics[width=1\linewidth]
    {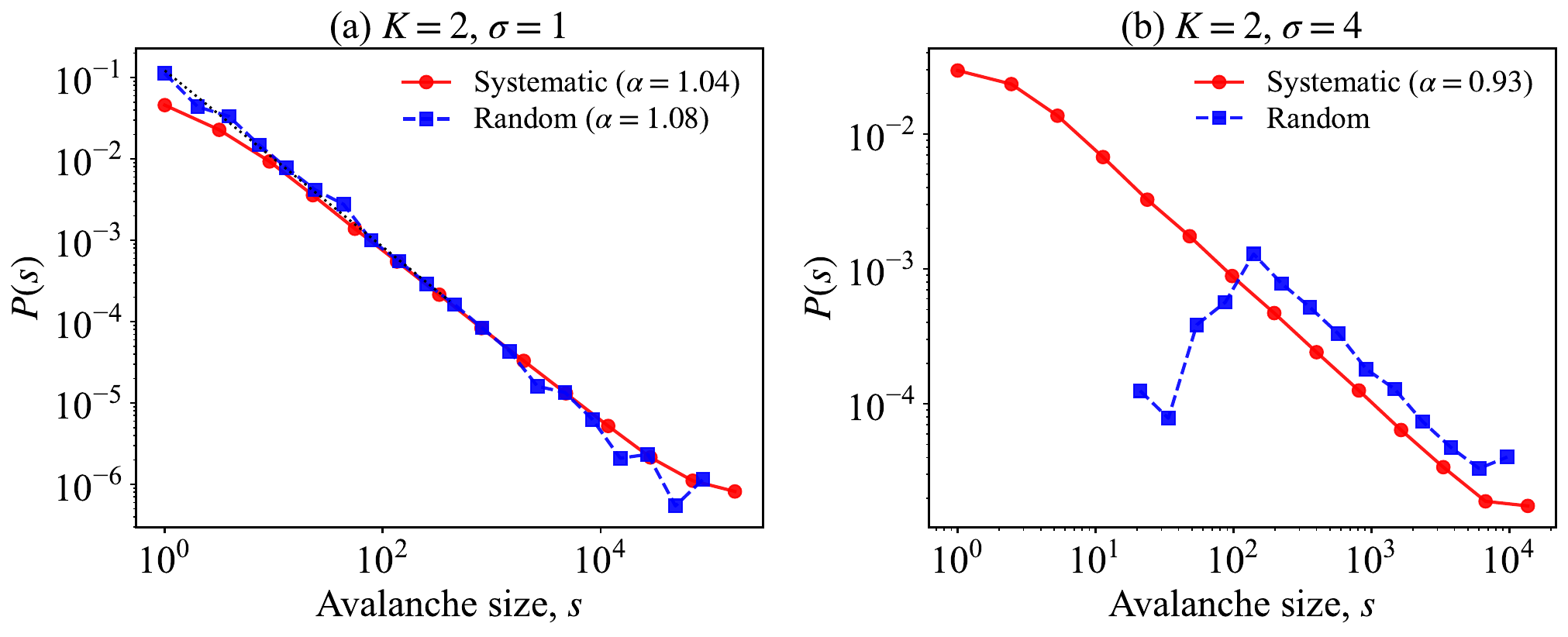}
    \caption{ Avalanche distributions of randomly and systematically diluted lattice at $c=0.6667$ and $c_s=0$ respectively for different disorder regime at $K=2$.}
    \label{fig:randomvssyscomp}
\end{figure}

 Avalanche-size distributions for systematic and randomly diluted systems at the same concentration $c=0.667$ for $K=2$ and $\sigma=1, 4$ is shown in Figure~\ref{fig:randomvssyscomp}. It is evident from the figure that the largest avalanche size is higher for systematic dilution. In a randomly diluted system, sites with small $z$ flip earlier at lower fields, well before the rest of the system, so only a small number of spins remain to take part in the largest avalanche. The slower rise in the hysteresis loop of the random dilution also contributes to the lower avalanche size. For the systematic case, $c_s=0$ all the sites have uniform coordination number, so they switch from the negative to positive magnetization within a narrow range of external fields with a steeper slope, forming a larger avalanche.
Power law is followed for both dilution types at low temperature and disorder. However, for $K=2$ at intermediate disorder $\sigma=4$, the power law persists for systematic dilution but fails for random dilution as shown in figure.~\ref{fig:randomvssyscomp}$(b)$. The difference arises from the local environment of the spins. Systematic dilution yields a regular honeycomb lattice with uniform $z=3$, so the only disorder is the random field. Random dilution at the same concentration generates a lattice with mixed coordination numbers of $z=0$ to $6$, which acts as additional disorder and shifts the system out of the power-law regime.
\begin{figure}[htb]
    \centering
    \includegraphics[width=\linewidth]{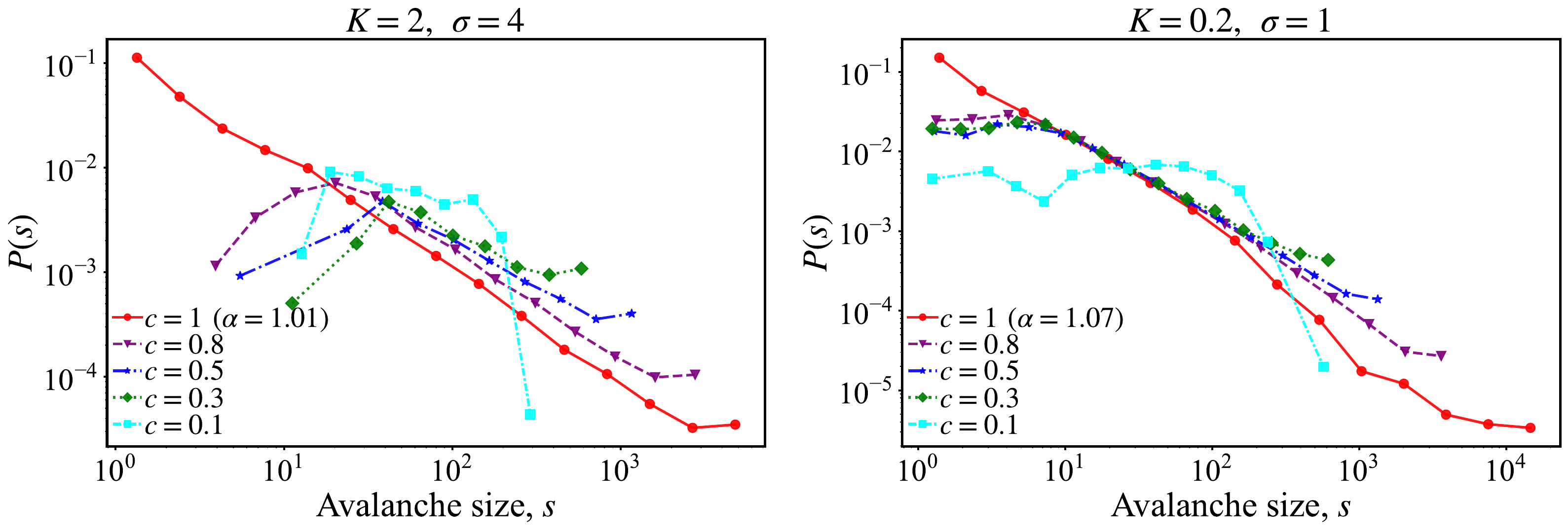}
    \caption{ Concentration dependence of avalanche size distribution in a randomly diluted triangular lattice of system size $999\times999$ at a) $K=2$, $\sigma=4$ and b) $K=0.2$, $\sigma=1$.}
    \label{fig:randomdiltemp}
\end{figure}

We now study the avalanche size distributions by varying concentrations $c$ on a randomly diluted system at the borderline parameters $(K,\sigma)=(2,4)$ and $(0.2,1)$, beyond which power-law behavior fails in the undiluted system as discussed in Section~\ref{subsec:Vmct}. Figure~\ref{fig:randomdiltemp} shows that the largest avalanche size decreases on lowering the concentration $c$. At $(K,\sigma)=(2,4)$ and $(0.2,1)$, even a small reduction in the concentration of magnetic sites ($c=0.8$) destroys the power-law behaviour, since dilution acts as an additional source of disorder and increases the effective disorder. This confirms that dilution narrows down the range of $\sigma$ and $K$ over which power-law is observed.
\begin{figure}[htb]
    \centering
    \includegraphics[width=\linewidth]{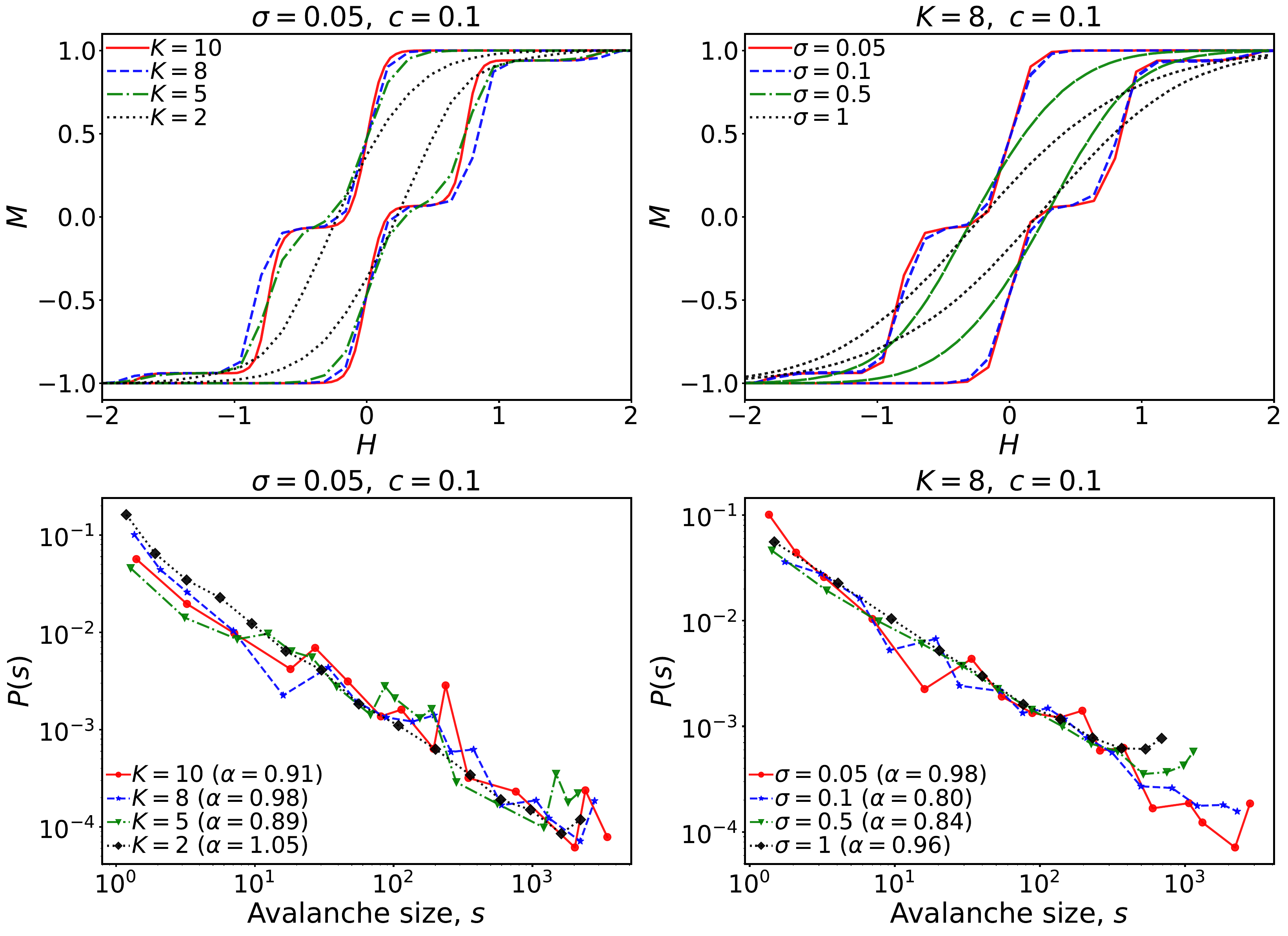}\\[1em]
  
    \caption{Hysteresis loops (top) and their corresponding avalanche size distributions (bottom) for fixed $c=0.1$ at: $\sigma=0.05$ with varying $K$(left); $K=8$ with varying $\sigma$(right).}
    \label{fig:randomdiltempp}
\end{figure}

The hysteresis loops and avalanche size distributions at extreme dilution, where only $10\%$ of the magnetic sites are present ($c=0.1$) are shown in Figure~\ref{fig:randomdiltempp}. We consider $\sigma=0.05$ because wasp waisted loop was observed for this value at zero temperature in the Bethe lattice. We find that this behaviour is also exhibited on triangular lattice at low temperatures $1/T=K\geq5$ for $\sigma=0.05$. The range of $\sigma$ over which this behavior appears, depends on $K$. At zero temperature, wasp-waisted behaviour is observed for $\sigma$ values up to 0.4 \cite{PhysRevE.85.011124}. As the temperature increases, the largest
disorder value $\sigma_{max}$ where wasp waisted loop appears decreases. For $K=8$, $\sigma_{max}=0.2$ whereas for $K=5$, $\sigma_{max}=0.05$. Beyond $K<5$, wasp-waisted behaviour is no longer observed for any $\sigma$. These results are presented in Figure~\ref{fig:randomdiltempp}$(a)$ and $(b)$.
Surprisingly, the corresponding avalanche distributions for the above parameters show power-law (refer to figure~\ref{fig:randomdiltempp}$(c)$ and $(d)$). Consistent with the regimes studied earlier, the largest avalanche size decreases with increasing temperature $T$ and disorder $\sigma$, even in the regions where wasp-waisted hysteresis is observed. The trend can be observed more clearly from the figure~\ref{fig:randomdiltempp}$(d)$.

\section*{Conclusion}
The combined effect of different parameters contributing to disorder in a system: onsite random field, temperature and dilution has been studied on a triangular lattice using RFIM. In particular, we have studied the finite temperature hysteresis loop and avalanche size distribution under two types of dilution: (a) Systematic removal of one sublattice of a triangular lattice to result to a honeycomb lattice and (b) randomly diluting the sites. With dilution, the range  of $K$ and $\sigma$ where power-law distribution of avalanche size is observed, gets reduced. This effect is more pronounced in random compared to systematic dilution. The explanation lies in the more degree of disorder in randomly diluted system with variation of different coordinated sites ranging from 0 to $6$ unlike systematic where the triangular lattice is transformed to honeycomb lattice where sites could have $z=6,5,4,3 $. 
Additionally, at extreme dilution with $10\%$ of site concentration, wasp waisted hysteresis loops similar to that of magnetic rocks is observed at finite low temperature $K>5$ and disorder $\sigma<0.2$. Interestingly, despite such strong dilution, power-law avalanche behaviour persists for low temperatures and weak disorder.
Our model thus provides a framework for investigating the combined effects of temperature, random-field disorder and site dilution together, as real materials and their measurements embody all these parameters. The results 
highlight  the importance of the spatial arrangement of magnetic sites in determining the extent of the region exhibiting power-law avalanche and the resulting different hysteresis behaviour.
We hope these simulation results offer a valuable perspective while measuring magnetic systems from  materials to rocks.

\section*{Acknowledgements}
NB would like to thank Department of Science and Technology (DST) for the INSPIRE Fellowship (DST/INSPIRE Fellowship/2025/IF250185). DT acknowledges DST, Anusandhan National Research Foundation (ANRF), Government of India, for financial support under the POWER Grant No. SPG/2022/000678. DT further acknowledges partial support from ANRF under the Partnerships for Accelerated Innovation and Research (PAIR) for the project JNU-PAIR Network on Science for Sustainable Future, File No. ANRF/PAIR/2025/000029/PAIR.
\bibliography{reference}

\end{document}